\documentclass[aps, preprint, groupedaddress, floatfix, longbibliography]{revtex4-2}

\usepackage{epsfig}
\usepackage{epstopdf}
\usepackage{graphicx}
\usepackage{amsmath}
\usepackage{color}
\usepackage[export]{adjustbox}
\usepackage[colorlinks=true, allcolors=blue]{hyperref}
\usepackage{lineno}
\usepackage{amssymb}

\begin{document}

\title{Robust accidental near-degeneracy as a route to time-reversal-symmetry-breaking superconductivity}

\author{Chengliang Xia$^1$, Hongquan Liu$^2$, Shengjie Zhou$^1$, Jiale Chen$^{1,3}$, Brian M. Andersen$^4$, Andreas Kreisel$^{4,5}$, Fan Yang$^{6}$, Congjun Wu$^{7,8,9,10}$, Hanghui Chen$^{1,11}$}
\affiliation{$^1$NYU-ECNU Institute of Physics, NYU Shanghai, Shanghai 200122, China\\
$^2$Department of Physics, Brown University, 182 Hope Street, Providence, RI 02912, USA\\
$^3$Key Laboratory of Polar Materials and Devices, Ministry of Education, East China Normal University, Shanghai 200241, China\\  
$^4$Niels Bohr Institute, University of Copenhagen, DK-2100 Copenhagen, Denmark\\
$^5$Department of Physics and Astronomy, Uppsala University, Box 524, 751 20 Uppsala, Sweden\\  
$^6$School of Physics, Beijing Institute of Technology, Beijing 100081, China\\
$^7$New Cornerstone Science Laboratory, Department of Physics, School of Science, Westlake University, Hangzhou 310024, Zhejiang, China\\
$^8$Institute for Theoretical Sciences, Westlake University, Hangzhou 310024, Zhejiang, China\\
$^9$Key Laboratory for Quantum Materials of Zhejiang Province, School of Science, Westlake University, Hangzhou 310024, Zhejiang, China\\
$^{10}$Institute of Natural Sciences, Westlake Institute for Advanced Study, Hangzhou 310024, Zhejiang, China\\
$^{11}$Department of Physics, New York University, New York, New York 10012, USA}
\date{\today}

\begin{abstract}
Intrinsic time-reversal-symmetry-breaking (TRSB) superconductivity can
arise from a complex combination of two pairing components,
$\Delta_1+i\Delta_2$. Crystal symmetry can enforce their degeneracy
when both components belong to the same multidimensional irreducible
representation. For components in different irreducible
representations, accidental degeneracy generally requires fine-tuning
of interaction strengths. Here we show that robust accidental
near-degeneracy can arise without fine-tuning due to an approximate
symmetry. In a two-orbital model on a square lattice, the absence of
interorbital hybridization and pair hopping leads to an exact
$[U(1)\times U(1)]\rtimes C_4$ symmetry that enforces degeneracy
between the extended-$s'$ and $d_{x^2-y^2}$ intraband pairing states,
irrespective of interaction strength. Restoring hybridization and pair
hopping lifts this degeneracy only weakly, yielding robust
near-degeneracy over a broad parameter range. Furthermore,
first-principles calculations for Sr$_2$RuO$_4$ reveal that this
mechanism produces near-degeneracy between two pairing
instabilities--extended-$s'$ and $d_{x^2-y^2}$. Biaxial tensile strain
substantially expands the interaction range in which the
near-degenerate extended-$s'$ and $d_{x^2-y^2}$ states are the leading
instabilities. Ginzburg-Landau analysis shows that this
near-degeneracy creates favorable conditions for the formation of an
$s'+ id$ TRSB state. Our results establish a microscopic mechanism for
robust near-degeneracy between distinct pairing representations,
suggesting a route to TRSB in Sr$_2$RuO$_4$ and other
unconventional superconductors.
\end{abstract}

\maketitle

\newpage

\section*{Introduction}

Time-reversal symmetry breaking (TRSB) in superconductors is a striking feature of unconventional superconductivity~\cite{Luke1998,PhysRevLett.97.167002,Maeno2024}. In an intrinsic TRSB state, the superconducting condensate itself breaks time-reversal symmetry. One common route is a two-component order parameter with a relative phase of $\pi/2$, written as $\Delta_1+i\Delta_2$~\cite{RevModPhys.63.239,Poniatowski2022}. Depending on the Ginzburg-Landau coefficients, this mixed state can have lower free energy than either pure component~\cite{RevModPhys.63.239}. A canonical example is chiral $p_x+ip_y$ pairing, which breaks time-reversal symmetry and can carry a nonzero Chern number in a fully gapped two-dimensional system~\cite{PhysRevB.61.10267,RevModPhys.88.035005}.

For the two components to form a mixed TRSB state, their pairing channels must be sufficiently close in energy. Crystal symmetry can enforce this degeneracy when the components belong to the same multidimensional irreducible representation. For example, in the tetragonal $D_{4h}$ point group, $p_x$ and $p_y$ transform as the two-dimensional $E_u$ representation, so their pairing instabilities are exactly degenerate, as enforced by symmetry~\cite{RevModPhys.63.239,Mackenzie2017}. By contrast, components from different irreducible representations are not symmetry-degenerate; achieving accidental degeneracy between them generally requires fine-tuning the interaction strengths~\cite{Kivelson2020}. Proposed examples of such composite states include extended-$s'$ + $id_{x^2-y^2}$~\cite{PhysRevLett.123.247001}, extended-$s'$+$id_{xy}$~\cite{PhysRevB.104.064507} and $d_{x^2-y^2} + ig_{xy(x^2-y^2)}$~\cite{Kivelson2020,PhysRevB.108.014502,PhysRevB.106.054516}. However, their accidental degeneracy is generally considered fragile to changes in interaction strengths~\cite{PhysRevLett.123.247001,Kivelson2020}.

Here we show that robust accidental near-degeneracy between pairing
states of different irreducible representations can arise without
fine-tuning. We first demonstrate, using a two-orbital model on a
two-dimensional (2D) square lattice, that the absence of interorbital
hybridization and pair hopping leads to an orbital-resolved $[U(1)
  \times U(1)] \rtimes C_4$ symmetry that makes the extended-$s'$ and
$d_{x^2-y^2}$ states exactly degenerate, irrespective of the
interaction strengths and independent of the many-body methods used to
treat them. Finite interorbital hybridization and pair hopping lift
this degeneracy only weakly, leaving the states near-degenerate over a
broad and physically reasonable parameter range.

We then combine first-principles density-functional-theory (DFT) calculations with random-phase-approximation (RPA) to study a prototypical unconventional superconductor Sr$_2$RuO$_4$. Sr$_2$RuO$_4$ has long been considered a leading candidate for chiral $p_x + ip_y$ superconductivity~\cite{TMRice_1995,RevModPhys.75.657}. However, recent Knight-shift measurements have challenged this interpretation, leaving the pairing symmetry and the origin of the reported TRSB superconductivity in Sr$_2$RuO$_4$ unresolved~\cite{Pustogow2019,doi:10.1073/pnas.2025313118,Maeno2024}. Our first-principles and RPA calculations reveal robust near-degeneracy between the extended-$s'$ and $d_{x^2-y^2}$ pairing channels over a broad range of interaction strengths. Furthermore, biaxial tensile strain substantially expands the interaction range over which the near-degenerate extended-$s'$ and $d_{x^2-y^2}$ states are the leading instabilities. Ginzburg-Landau analysis shows that this near-degeneracy creates favorable conditions to stabilize an $s' + id$ TRSB state. Our work provides a robust near-degeneracy mechanism for pairing states of distinct irreducible representations, which serves as a route to TRSB superconductivity in Sr$_2$RuO$_4$ and other unconventional superconductors.

Details of the first-principles and RPA calculations are provided in Methods and the Supplementary Information.

\section*{Results}

\subsection*{A two-orbital model and robust near-degeneracy}

\begin{figure}[t]
\includegraphics[angle=0,width=0.9\textwidth,center]{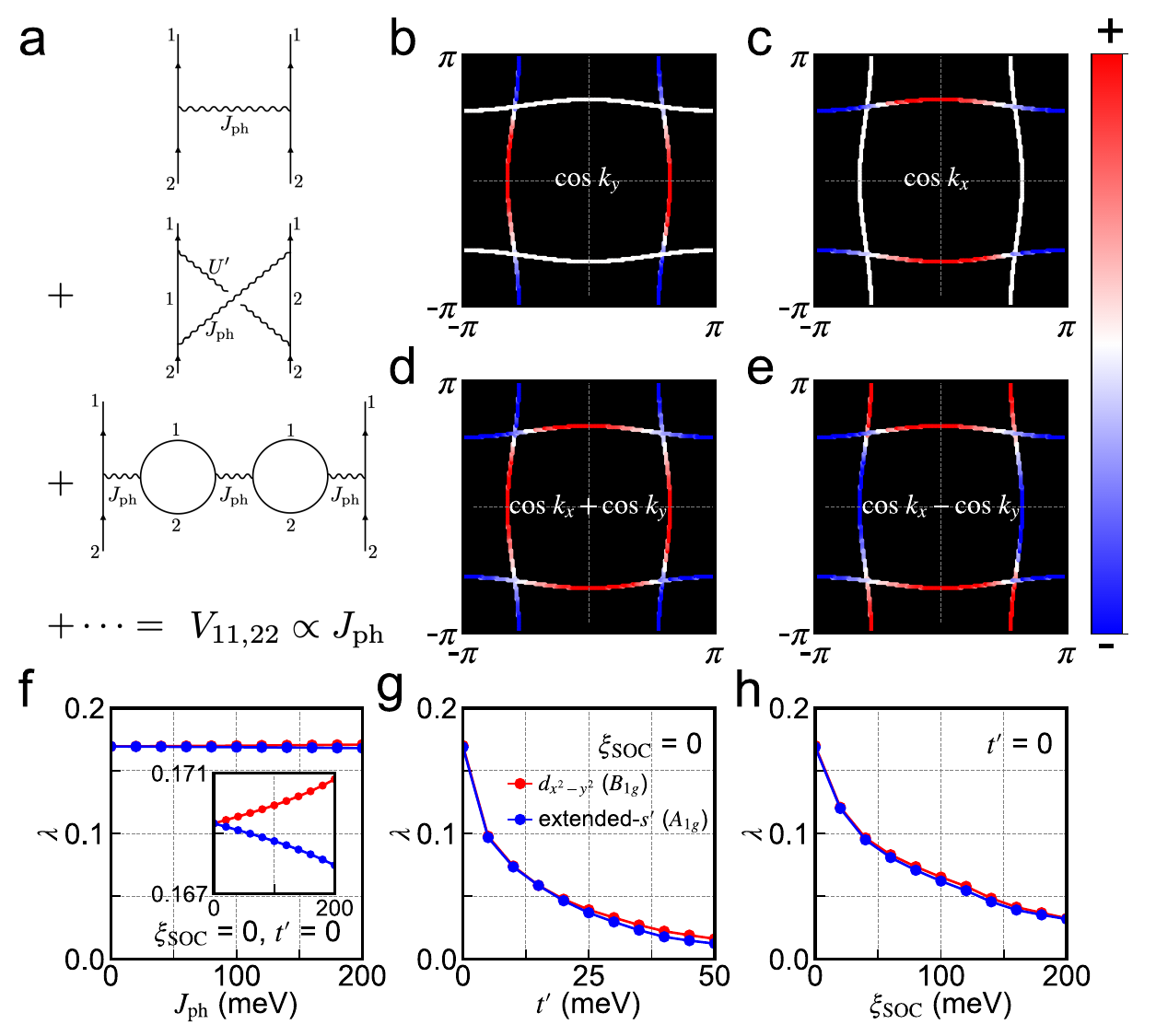}
\caption{\label{fig:model} \textbf{Two-orbital model.}
  (a) Feynman diagram for $V_{11,22}(\mathbf{k},\mathbf{k}')$ in RPA, in which every term involves the pair-hopping processes. (b, c) Two exactly degenerate superconducting gap functions $\Delta(\textbf{k})$ of the two-orbital model in the absence of pair-hopping, interorbital hopping and atomic SOC. The two gap functions are proportional to (b) $\cos k_y$ and (c) $\cos k_x$, respectively. (d, e) Linear combinations of the two degenerate gap functions, yielding two other degenerate gap functions. One is proportional to (d) $\cos k_x + \cos k_y$ (extended-$s'$ pairing) and the other is proportional to (e) $\cos k_x - \cos k_y$ ($d_{x^2-y^2}$ pairing). (f-h) Two leading superconducting eigenvalues of the two-orbital model obtained by the RPA method. The red symbols are for the $d_{x^2-y^2}$ ($B_{1g}$) state and the blue symbols are for the extended-$s'$ state ($A_{1g}$). (f) The pair-hopping strength $J_{\mathrm{ph}}$ varies, while the SOC strength $\xi_{\mathrm{SOC}}$ and interorbital hopping $t'$ vanish. (g) The interorbital hopping $t'$ varies, while $\xi_{\mathrm{SOC}}$ vanishes. (h) The SOC strength $\xi_{\mathrm{SOC}}$ varies, while the interorbital hopping $t'$ vanishes. In both (g) and (h), we set $J_{\mathrm{ph}}$ = 100 meV. In (f-h), the total occupancy is fixed at $n_{\rm{occ}}$ = 1.6 and the interaction strength $U$ is fixed at 0.44 eV.}
\end{figure}

We first study an interacting two-orbital model on a 2D square lattice with $C_4$ rotation symmetry about the $z$ axis~\cite{PhysRevA.83.063621,PhysRevLett.112.217201}. The basis comprises $d_{xz}$ and $d_{yz}$ orbitals on the same site (labelled as 1 and 2 for shorthand). The full Hamiltonian is:
\begin{equation}
\label{eqmodel} 
\hat{H}=\hat{H}_0+\hat{H}_{\rm{int}} =  \sum_{\textbf{k} s} \hat{\Psi}^{\dagger}_{\textbf{k}s}\mathcal{H}_0(\textbf{k},s)\hat{\Psi}_{\textbf{k}s} + \hat{H}_{\rm{int}}
\end{equation}  
where $\hat{\Psi}^{\dagger}_{\textbf{k}s} = (\hat{c}^{\dagger}_{1\textbf{k}s}, \hat{c}^{\dagger}_{2\textbf{k}s})$ are the creation operators for an electron on $d_{xz}$ and $d_{yz}$ orbitals with momentum $\textbf{k}$ and spin $s$. $\mathcal{H}_0(\textbf{k},s)$ is a $2\times 2$ matrix:
\begin{equation}
  \label{eqn:Xmodel2}
\mathcal{H}_0(\textbf{k},s) = \left[\begin{matrix}
\varepsilon_{1}(\textbf{k}) & v_{s}(\textbf{k})\\
v_{s}^{*}(\textbf{k}) & \varepsilon_{2}(\textbf{k})
\end{matrix}\right]
\end{equation}
where $\varepsilon_1(\textbf{k}) = -2t_1\cos k_x -2t_2\cos k_y$ and $\varepsilon_2(\textbf{k}) = -2t_2\cos k_x -2t_1\cos k_y$ and $v_{s}(\textbf{k}) = -\frac{i}{2}s\xi_{\rm{SOC}} - 4t'\sin k_x \sin k_y$ where $s=\pm 1$ for spin up and down, respectively. Here the interorbital hybridization term $v_{s}(\textbf{k})$ includes both physical hopping $t'$ and atomic SOC $\xi_{\rm{SOC}}$, the latter of which produces an effective interorbital hybridization. The interaction is the standard Slater-Kanamori interaction~\cite{10.1143/PTP.30.275} for two orbitals:
\begin{eqnarray}
  \label{eqn:Hint}  \nonumber \hat{H}_{\rm{int}} = U\sum_{i,\nu=1,2}\hat{n}_{i \nu\uparrow}\hat{n}_{i \nu \downarrow} + \sum_{i, ss'}(U'-J_H\delta_{s s'}) \hat{n}_{i 1 s} \hat{n}_{i 2 s'}  \\
  -J_{H}\sum_{i} \left(  \hat{c}^{\dagger}_{i 1 \downarrow}\hat{c}^{\dagger}_{i 2 \uparrow}\hat{c}_{i 2 \downarrow}\hat{c}_{i 1 \uparrow} + \textrm{h.c.} \right)
  -J_{\rm{ph}}\sum_{i} \left( \hat{c}^{\dagger}_{i 1 \downarrow}\hat{c}^{\dagger}_{i 1 \uparrow}\hat{c}_{i 2 \downarrow}\hat{c}_{i 2 \uparrow} + \textrm{h.c.}\right)
\end{eqnarray}
where $i$ labels the lattice sites. $U$ and $U'$ are the intraorbital and
interorbital interaction strengths. $J_H$ and $J_{\rm{ph}}$ are the
Hund's coupling and the pair-hopping strength.

For the model Eq.~(\ref{eqmodel}), we show within the RPA that
irrespective of interaction strengths $U$, $U'$ and $J_H$, all
intraband pairing eigenvalues of the linearized gap equation occur
in degenerate pairs, when the two orbitals are decoupled in the
tight-binding Hamiltonian $\hat{H}_0$ (i.e. $v_{s}(\textbf{k})=0$) and the
pair-hopping term vanishes (i.e. $J_{\rm{ph}} = 0$).

We outline the key steps below, with the complete proof provided in
the Supplementary Note 1. The first key observation is that when
$v_{s}(\textbf{k})=0$, in the linearized gap equation, the intraband
pairing and the interband pairing are completely decoupled:
\begin{equation}
  \lambda\begin{pmatrix} \Delta_{11}(\mathbf{k}) \\ \Delta_{22}(\mathbf{k}) \\ 
 \Delta_{12}(\mathbf{k}) \\ \Delta_{21}(\mathbf{k})
  \end{pmatrix}
  = -\sum_{\mathbf{k}'} \begin{pmatrix} \widetilde{V}_{11,11}(\mathbf{k},\mathbf{k}') & \widetilde{V}_{11,22}(\mathbf{k},\mathbf{k}') & 0  & 0 \\ \widetilde{V}_{22,11}(\mathbf{k},\mathbf{k}') & \widetilde{V}_{22,22}(\mathbf{k},\mathbf{k}') & 0  & 0 \\ 0 & 0 & \widetilde{V}_{12,12}(\mathbf{k},\mathbf{k}') & \widetilde{V}_{12,21}(\mathbf{k},\mathbf{k}') \\
0 & 0 & \widetilde{V}_{21,12}(\mathbf{k},\mathbf{k}') & \widetilde{V}_{21,21}(\mathbf{k},\mathbf{k}')\\
  \end{pmatrix}
  \begin{pmatrix} \Delta_{11}(\mathbf{k}') \\ \Delta_{22}(\mathbf{k}') \\ 
\Delta_{12}(\mathbf{k}') \\ \Delta_{21}(\mathbf{k}')
  \end{pmatrix}
\label{eq:gapAA}
\end{equation}
We focus on the intraband pairing, since the interband pairing is
usually negligible. In the intraband block, $\widetilde{V}_{m m, nn}(\textbf{k},\textbf{k}') = V_{mm,nn}(\textbf{k},\textbf{k}')\tanh\left[\xi_n(\textbf{k}')/(2T)\right]/\left[2\xi_n(\textbf{k}')\right]$ where $V_{mm, nn}(\textbf{k},\textbf{k}')$ is the pairing potential in the
band basis, $T$ is the temperature, and $\xi_n(\textbf{k}) = \varepsilon_n(\textbf{k})-\mu$ with $\mu$ being the chemical potential. Fig.~\ref{fig:model}(a) shows the Feynman diagram for
$V_{11,22}(\mathbf{k},\mathbf{k}')$, in which every term turns out to involve
the pair-hopping processes. Therefore, when the pair-hopping strength
$J_{\rm{ph}}=0$, we have a vanishing
$V_{11,22}(\mathbf{k},\mathbf{k}')$. Then Eq.~\eqref{eq:gapAA} is
further decoupled into:
\begin{equation}
\lambda\begin{pmatrix} \Delta_{11}(\mathbf{k}) \\ \Delta_{22}(\mathbf{k}) \end{pmatrix}
= -\sum_{\mathbf{k}'} \begin{pmatrix} \widetilde{V}_{11,11}(\mathbf{k},\mathbf{k}') & 0  \\ 0  & \widetilde{V}_{22,22}(\mathbf{k},\mathbf{k}') \end{pmatrix}
\begin{pmatrix} \Delta_{11}(\mathbf{k}') \\ \Delta_{22}(\mathbf{k}') \end{pmatrix}
\label{eq:gapBB}
\end{equation}
This leads to an orbital-resolved $U(1)\times U(1)$ symmetry, which forbids pair transfer between the two orbitals.

In the absence of $v_{s}(\textbf{k})$, the following relations follow from $C_4$ symmetry:
\begin{eqnarray}
V_{11,11}(R\mathbf{k},R\mathbf{k}')  = V_{22,22}(\mathbf{k}, \mathbf{k}') \\
\xi_1(R\mathbf{k})  = \xi_2(\mathbf{k}) 
\label{eq:gapCC}
\end{eqnarray}
where $R$ is an operator of $C_4$ rotation about the $z$ axis that acts on
$\textbf{k}$. Therefore, if one finds a $\Delta(\textbf{k})$ that
satisfies $\lambda \Delta(\textbf{k}) = -\sum_{\textbf{k}'}\widetilde{V}_{11,11}(\textbf{k},\textbf{k}')\Delta(\textbf{k}')$,
then we always have $\lambda \Delta(R\textbf{k}) = -\sum_{\textbf{k}'}\widetilde{V}_{22,22}(\textbf{k},\textbf{k}')\Delta(R\textbf{k}')$. Thus
the following two eigenvectors $|\lambda_1\rangle =\big(\Delta(\textbf{k}),0\big)^T$ and $|\lambda_2\rangle = \big(0,\Delta(R\textbf{k})\big)^T$ are exactly degenerate. In summary, we
prove that based on the model Eq.~\eqref{eqmodel}, given that
$v_{s}(\textbf{k})=J_{\rm{ph}}=0$, the intraband pairing eigenvalues of
the corresponding
linearized gap equation are always doubly degenerate. In passing, we
note that even if we study the full gap equation instead of the
linearized gap equation, the same conclusion still holds. See
Supplementary Note 1 for details.

We emphasize that although we use RPA to derive the pairing potential
explicitly, the twofold degeneracy in the absence of interorbital
hybridization and pair hopping follows from the orbital-resolved
$\left[U(1)\times U(1)\right]\rtimes C_4$ symmetry. The degeneracy
holds at any interaction strength and is independent of the
many-body method used to calculate the pairing potential.
The symmetry has two consequences. First, the two $U(1)$ factors
enforce separate conservation of particle number in the $d_{xz}$
and $d_{yz}$ orbitals, so the two intraband pairing channels do not
couple. Second, a $90^\circ$ rotation relates the two orbitals and
ensures that their pairing kernels have identical spectra. Therefore
the two rotation-related orbital gap functions share the same
pairing eigenvalue, as do their linear combinations.

To test the above conclusion, we numerically solve the linearized gap
equation on the model Eq.~(\ref{eqmodel}). The pairing potential is
based on RPA.  We first set $v_{s}(\textbf{k})=J_{\rm{ph}}=0$ and
employ the parameters $(t_1, t_2, U, U', J_H)=(305, 41, 440, 352, 44)$
meV with the total occupancy set to 1.6. The property of double
degeneracy is independent of these parameter
values. Fig.~\ref{fig:model}(b) and (c) show the two leading
eigenvectors, which, as expected, are exactly degenerate. These two
eigenvectors are related by a $C_4$ rotation operation. Specifically,
in Fig.~\ref{fig:model}(b), a superconducting gap opens on the
$d_{xz}$-derived Fermi surface, which varies as $\cos k_y$, while the
$d_{yz}$-derived Fermi surface has a vanishing superconducting gap.
In Fig.~\ref{fig:model}(c), on the other hand, a superconducting gap
opens on the $d_{yz}$-derived Fermi surface, which varies as $\cos
k_x$, while the $d_{xz}$-derived Fermi surface has a vanishing
superconducting gap. We note that for these two superconducting
eigenvectors, neither $|\lambda_1 \rangle = (\cos k_y, 0)^T$ nor
$|\lambda_2 \rangle = (0,\cos k_x)^T$ is an irreducible representation
of $D_{4h}$ point group. However, since they are exactly degenerate,
their linear combinations are still degenerate. Therefore, we have
$|\lambda_{+} \rangle \propto (\cos k_y, \cos k_x)^T$ corresponding to
the extended-$s'$ pairing symmetry, and $|\lambda_{-} \rangle \propto
(\cos k_y, -\cos k_x)^T$ corresponding to the $d_{x^2-y^2}$ pairing
symmetry. The solutions $|\lambda_{+} \rangle$ and $|\lambda_{-}
\rangle$ are shown in Fig.~\ref{fig:model}(d) and (e),
respectively. These two solutions are the $A_{1g}$ and $B_{1g}$
irreducible representations of $D_{4h}$ point group.

Next we turn on the pair-hopping term in the
interaction. Fig.~\ref{fig:model}(f) shows the two leading
superconducting eigenvalues $\lambda_1$ and $\lambda_2$ as a function
of $J_{\rm{ph}}$. As $J_{\rm{ph}}$ increases, the degeneracy is lifted
only weakly.  The inset shows that within a physically reasonable
range of $J_{\rm{ph}}$, the double degeneracy is only perturbed by a
few percent. Given this weak effect, we set $J_{\rm{ph}} = 100$ meV
and then turn on $v_{s}(\textbf{k})$ which consists of atomic SOC
$\xi_{\rm{SOC}}$ and interorbital hopping
$t'$. Fig.~\ref{fig:model}(g) shows the two leading eigenvalues as a
function of $t'$ with $\xi_{\rm{SOC}} =0$. We find that when $t'$
varies in a reasonable range, the exact double degeneracy is also
lifted only weakly. Fig.~\ref{fig:model}(h) shows the two leading
superconducting eigenvalues as a function of $\xi_{\rm{SOC}}$ with
$t'=0$. Similarly, we find a small splitting of the degeneracy between
$\lambda_1$ and $\lambda_2$ in a wide range of
$\xi_{\rm{SOC}}$. Together, this shows that near-degeneracy is robust
over broad parameter ranges of $t'$ and $\xi_{\rm{SOC}}$, even in the presence of
pair-hopping interaction.

We note that adding a $d_{xy}$ orbital to the model in
Eq.~(\ref{eqmodel}) preserves the twofold degeneracy of the intraband
pairing eigenvalues in the $d_{xz}$ and $d_{yz}$ sectors, provided
that the three orbitals remain decoupled in
$\mathcal{H}_0(\textbf{k},s)$ and that $J_{\rm{ph}}=0$. Because $C_4$
does not relate the $d_{xy}$ sector to either the $d_{xz}$ or the
$d_{yz}$ sector, its pairing eigenvalues need not have degenerate
partners. Weak interorbital hybridization and pair hopping can lift
the exact degeneracy, leaving near-degenerate pairs alongside
non-degenerate solutions. The largest pairing eigenvalue can therefore
belong either to the near-degenerate pair or to a separate,
non-degenerate solution. In the following sections, we examine these
possibilities in Sr$_2$RuO$_4$ and show that biaxial tensile strain
broadens the range of interaction strengths over which the
near-degenerate pair has the two largest pairing eigenvalues.

\subsection*{Crystal structure and electronic structure of Sr$_2$RuO$_4$}

Next we combine DFT~\cite{PhysRev.136.B864,PhysRev.140.A1133} and RPA 
calculations to demonstrate robust near-degeneracy in the
unconventional superconductor Sr$_2$RuO$_4$.

\begin{figure}[t]
\includegraphics[angle=0,width=1.0\textwidth]{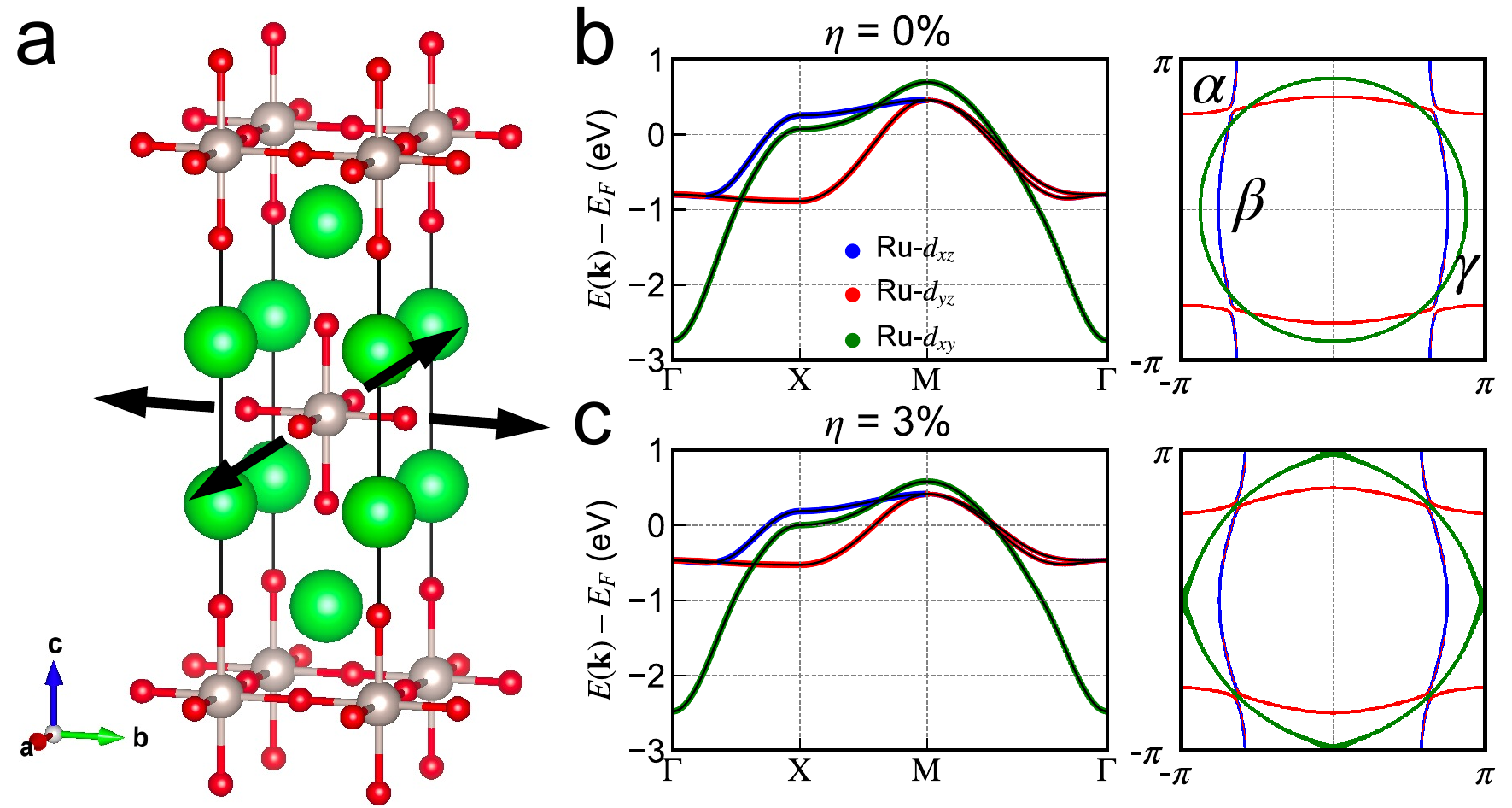}
\caption{\label{fig_DFT} \textbf{Crystal structure and electronic structure.} (a) Crystal structure of Sr$_2$RuO$_4$. Black arrows indicate biaxial tensile strain. (b, c) Orbital-projected band structure and Fermi surface of Sr$_2$RuO$_4$ (b) without strain ($\eta$ = 0\%) and (c) under 3\% biaxial tensile strain ($\eta$ = 3\%). Colors indicate the orbital character: blue for Ru-$d_{xz}$, red for Ru-$d_{yz}$, and green for Ru-$d_{xy}$. The Fermi surface has three Fermi sheets ($\alpha$, $\beta$, and $\gamma$), as labeled in the right panel of (b). Spin–orbit coupling (SOC) is not included in these calculations.}
\end{figure}

Fig.~\ref{fig_DFT}(a) shows the crystal structure of Sr$_2$RuO$_4$
under ambient conditions. It crystallizes in a body-centered
tetragonal structure (space group $I4/mmm$
No. 139)~\cite{HUANG1994355}. Sr$_2$RuO$_4$ belongs to the
Ruddlesden-Popper phase with
$n=1$~\cite{10.1021/acs.nanolett.0c04963}. It naturally has a layered
structure. Interlayer coupling is weak and thus the electronic
structure is quasi two-dimensional (2D), as confirmed by the full
three-dimensional Fermi surface that exhibits very weak $k_z$
dispersion (see Supplementary Fig. 4 of Supplementary Note 3). The
left panel of Fig.~\ref{fig_DFT}(b) shows the near-Fermi-level
electronic band structure of one formula unit of Sr$_2$RuO$_4$ under
ambient conditions (i.e. without strain) and without
spin-orbit coupling (SOC). There are three bands crossing the Fermi
level. They are derived from three Ru-$t_{2g}$ orbitals. The
corresponding 2D Fermi surface is shown in the right panel. The three
Fermi sheets are labelled as $\alpha$, $\beta$ and
$\gamma$~\cite{PhysRevLett.84.2662,PhysRevLett.85.5194}. Next we apply
biaxial tensile strain to Sr$_2$RuO$_4$. Phonon calculations show that
under 3\% biaxial tensile strain, Sr$_2$RuO$_4$ is still dynamically
stable in the $I4/mmm$ structure (see Supplementary Fig. 5 of
Supplementary Note 4). Fig.~\ref{fig_DFT}(c) shows the
near-Fermi-level electronic band structure and the corresponding Fermi
surface of Sr$_2$RuO$_4$ under 3\% biaxial tensile strain. The
$\gamma$ Fermi sheet is slightly larger than in the unstrained
case. This change in the Fermi surface has an important effect on the
superconducting gap structure, which will be explained in the
subsequent sections.

Sr$_2$RuO$_4$ has a sizable atomic
SOC~\cite{PhysRevB.65.220502,PhysRevB.94.224507}, whose strength is
about 100 meV. The electronic structure of Sr$_2$RuO$_4$ with SOC is
shown in Supplementary Fig. 6 of Supplementary Note 5. We find that both under
ambient conditions and under biaxial tensile strain, the
near-Fermi-level electronic structure of Sr$_2$RuO$_4$ is similar to
that without SOC.

\subsection*{Superconducting phase diagram}

\begin{figure}[t]
\includegraphics[angle=0,width=1.0\textwidth]{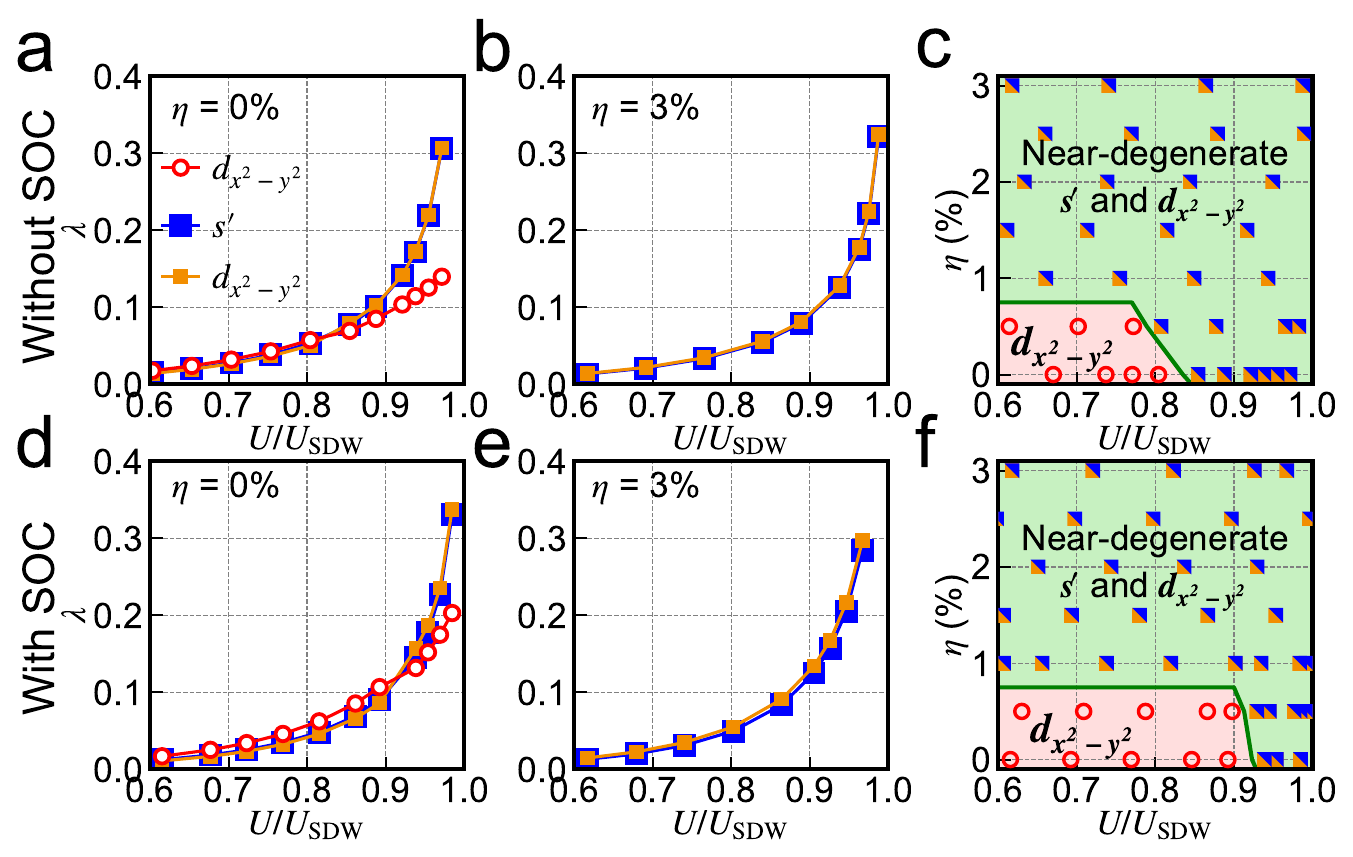}
\caption{\label{fig_RPA} \textbf{Superconducting phase diagram.} (a) Leading and subleading eigenvalues $\lambda$ of Sr$_2$RuO$_4$ without strain ($\eta$ = 0\%), obtained by solving the linearized gap equation and using the RPA method. SOC is not included in the calculation. The horizontal axis is the relative interaction strength ($U$/$U_{\mathrm{SDW}}$). Red symbols refer to a non-degenerate $d_{x^2-y^2}$ pairing symmetry. The blue and orange symbols refer to two near-degenerate pairing states, extended-$s'$ (blue) and $d_{x^2-y^2}$ (orange). (b) Two leading eigenvalues $\lambda$ of Sr$_2$RuO$_4$ under 3\% biaxial tensile strain ($\eta$ = 3\%), obtained by solving the linearized gap equation and using the RPA method. SOC is not included in the calculation. The two leading eigenvalues correspond to the near-degenerate extended-$s'$ (blue) and $d_{x^2-y^2}$ (orange) pairing states. (c) Leading pairing instabilities of Sr$_2$RuO$_4$ as a function of relative interaction strength ($U$/$U_{\mathrm{SDW}}$) and biaxial tensile strain ($\eta$). SOC is not included in the calculation. The red open symbols mean that the leading superconducting instability is a non-degenerate $d_{x^2-y^2}$ pairing state. The blue/orange solid symbols mean that the near-degenerate extended-$s'$ (blue) and $d_{x^2-y^2}$ (orange) pairing states are the leading superconducting instabilities. (d-f) Same as (a-c), respectively, but SOC is included in the calculation.}
\end{figure}

We use maximally localized Wannier
functions~\cite{RevModPhys.84.1419,MOSTOFI2008685} to construct a
three-orbital effective tight-binding model and add a local
Slater-Kanamori interaction on the three Ru-$t_{2g}$ orbitals. Then we
use RPA to build the pairing potential and solve the linearized gap
equation. See Methods for details. Fig.~\ref{fig_RPA}(a) shows the
leading and subleading superconducting eigenvalues $\lambda$ of
Sr$_2$RuO$_4$ under ambient conditions and without SOC. Within RPA
calculations, $\lambda$ monotonically increases with the interaction
$U$, until a spin-density-wave (SDW) instability is triggered. The
critical value for the interaction is labelled as $U_{\rm{SDW}}$. The
precise value of $U_{\rm{SDW}}$ is found in Supplementary Fig. 7 of Supplementary
Note 6. From Fig.~\ref{fig_RPA}(a), we find that remarkably, there are
always two near-degenerate eigenvalues, as shown by the blue and orange
symbols, irrespective of interaction strength $U/U_{\rm{SDW}}$. This
is reminiscent of the model Eq.~(\ref{eqmodel}). For $U/U_{\rm{SDW}} >0.83$,
these two near-degenerate superconducting eigenvalues become
leading. They correspond to an extended-$s'$ pairing symmetry
($A_{1g}$) and a $d_{x^2-y^2}$ pairing symmetry ($B_{1g}$),
respectively. When $U/U_{\rm{SDW}} < 0.83$, there is competition
between a non-degenerate $d_{x^2-y^2}$ state and the near-degenerate
pair, with the former slightly favored. This is consistent with
previous studies~\cite{Profe2024,PhysRevLett.123.247001,PhysRevLett.123.217005}.
We note that the $d_{x^2-y^2}$ gap function in the near-degenerate
solutions (orange symbol) is distinct from that in the non-degenerate
solution (red symbol). We discuss this difference in the next section.

When Sr$_2$RuO$_4$ is under 3\% biaxial strain, the non-degenerate
$d_{x^2-y^2}$ superconducting eigenvalue is strongly suppressed and
thus the near-degenerate pair (extended-$s'$ and $d_{x^2-y^2}$) is the
leading instability over the entire range of interaction strengths
investigated. This is shown in Fig.~\ref{fig_RPA}(b). While
extended-$s'$ and $d_{x^2-y^2}$ belong to different irreducible
representations of $D_{4h}$ point group, Ginzburg-Landau analysis shows 
that the near-degeneracy makes it favorable to couple these pairing
symmetries and form an $s' + id$ superconducting state, thereby breaking
time-reversal symmetry (see Supplementary Note 2).

Fig.~\ref{fig_RPA}(c) summarizes the leading superconducting
instability of Sr$_2$RuO$_4$ as a function of relative interaction
strength ($U/U_{\textrm{SDW}}$) and biaxial strain $\eta$. We find
that when Sr$_2$RuO$_4$ is under ambient conditions or at small
biaxial tensile strain, if the interaction strength is above a
critical value, the leading superconducting instability is a
near-degenerate pair of extended-$s'$ and $d_{x^2-y^2}$ states. Furthermore,
a biaxial tensile strain larger than 1\% substantially broadens the
interaction region that favors the near-degenerate pair of
extended-$s'$ and $d_{x^2-y^2}$ states in Sr$_2$RuO$_4$.


Panels (d–f) of Fig.~\ref{fig_RPA} show the corresponding results with
SOC. We find that SOC tends to favor the non-degenerate $d_{x^2-y^2}$
pairing~\cite{Profe2024}.  However, for $U/U_{\rm{SDW}} > 0.92$, we
still find an interaction region in which the near-degenerate
extended-$s'$ and $d_{x^2-y^2}$ states are the leading instabilities.
Fig.~\ref{fig_RPA}(e) shows that under 3\% biaxial tensile strain,
even in the presence of SOC, in the entire range of interaction
strength investigated, the near-degenerate pair of extended-$s'$ and
$d_{x^2-y^2}$ states has the two largest superconducting eigenvalues.
Finally, Fig.~\ref{fig_RPA}(f) shows the leading pairing states with
SOC. We find that regardless of SOC, biaxial tensile strain broadens
the interaction region in which the near-degenerate extended-$s'$ and
$d_{x^2-y^2}$ states are favored.

\subsection*{Superconducting gap structure and susceptibility}

\begin{figure}[t]
\includegraphics[angle=0,width=1.0\textwidth]{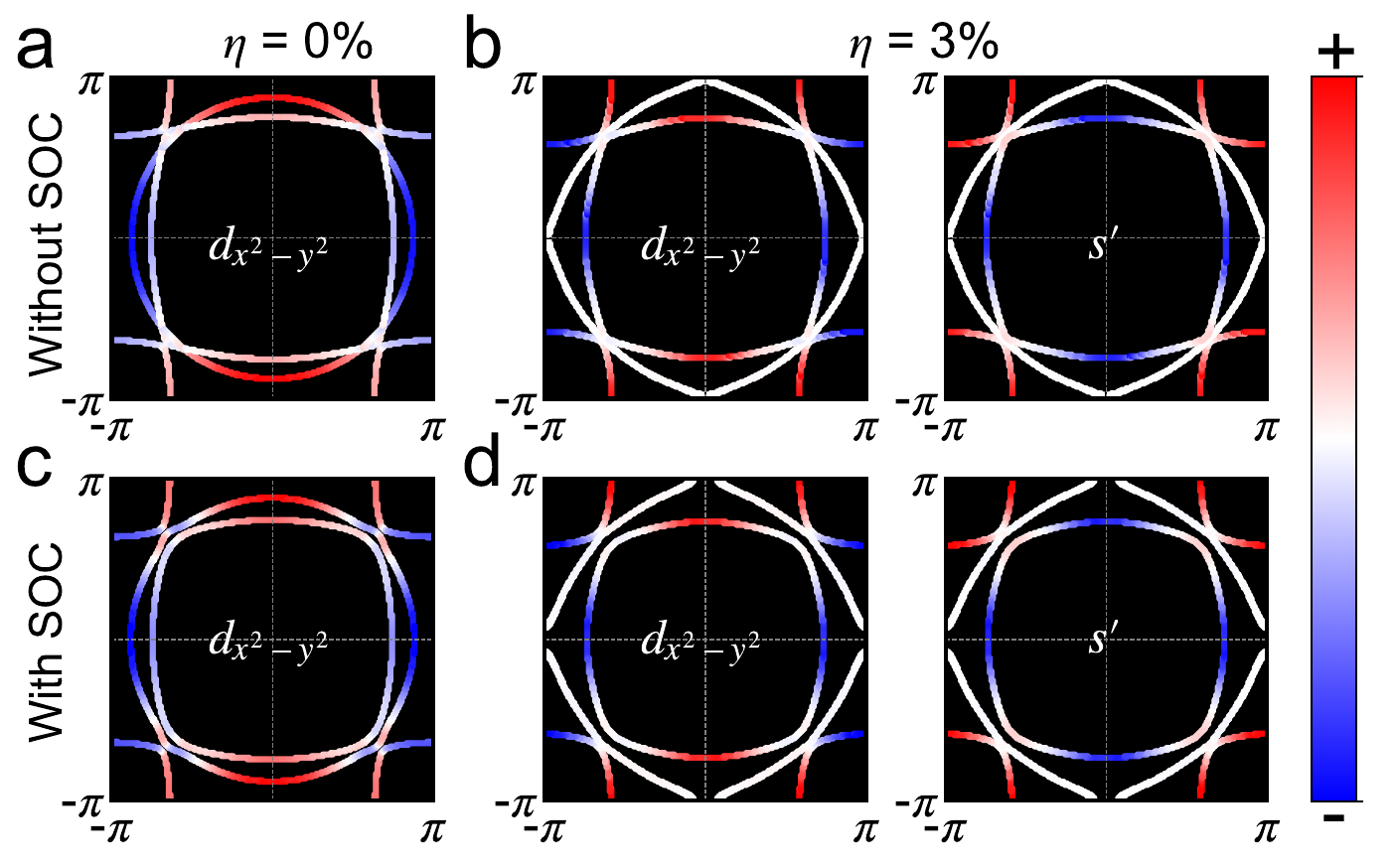}
\caption{\label{fig_gap} \textbf{Superconducting gap structure.} (a) Gap function of the leading superconducting instability in Sr$_2$RuO$_4$ without strain ($\eta$ = 0\%), calculated at $U$ = 0.40 eV without SOC. It exhibits $d_{x^2-y^2}$ pairing symmetry. The superconducting gaps on all three Fermi sheets are comparable in magnitude. (b) Gap functions of two near-degenerate leading superconducting instabilities in Sr$_2$RuO$_4$ under 3\% biaxial tensile strain ($\eta$ = 3\%), calculated at $U$ = 0.40 eV without SOC. They exhibit $d_{x^2-y^2}$ and extended-$s'$ pairing symmetries, respectively. The superconducting gap magnitude on the $\alpha$ and $\beta$ Fermi sheets is substantially larger than that on the $\gamma$ Fermi sheet. (c, d) Same as (a, b), respectively, but calculated at $U$ = 0.48 eV with SOC.}
\end{figure}

Next, we explain why biaxial strain expands the interaction region in
which the near-degenerate pair (extended-$s'$ and $d_{x^2-y^2}$) is
favored over the non-degenerate $d_{x^2-y^2}$ solution.
Fig.~\ref{fig_gap} shows the gap structures of the leading
superconducting instabilities in Sr$_2$RuO$_4$ under various
conditions, calculated at $U = 0.4$ eV without SOC and at $U = 0.48$
eV with SOC. Fig.~\ref{fig_gap}(a) shows the leading gap structure
under ambient conditions without SOC at $U = 0.4$ eV. Since this
interaction strength is below the critical value, the leading
superconducting instability is a non-degenerate $d_{x^2-y^2}$
state. We note that because we solve the linearized gap equation, the
absolute magnitude of the superconducting gap is not
determined. Therefore we normalize the maximum gap magnitude to
one. However, the relative gap magnitudes on different Fermi sheets
are meaningful and play a key role here. From Fig.~\ref{fig_gap}(a),
we find that the superconducting gap magnitudes on the three Fermi
sheets are comparable, consistent with previous
studies~\cite{Profe2024,PhysRevLett.123.247001,PhysRevLett.123.217005}.
By comparison, Fig.~\ref{fig_gap}(b) shows the leading gap structures
under 3\% biaxial tensile strain without SOC. At the same interaction
strength, the near-degenerate $d_{x^2-y^2}$ and extended-$s'$
states are the leading instabilities. A key effect of biaxial
strain is that, for both pairing states, the superconducting gap
magnitude on the $\alpha/\beta$ sheets is substantially larger than
that on the $\gamma$ sheet. Since the $\gamma$ Fermi sheet is
predominantly derived from the Ru-$d_{xy}$ orbital, this suggests that
the Ru-$d_{xy}$ orbital plays a less important role in pairing,
leaving the Ru-$d_{xz}/d_{yz}$ orbitals as the primary contributors to
superconductivity~\cite{PhysRevLett.105.136401,PhysRevB.107.014505}.
In this regime, the original two-orbital model in
Eq.~(\ref{eqmodel}) provides a basis for understanding the robust
near-degeneracy. Fig.~\ref{fig_gap}(c) and (d) show the gap structures
with SOC. The results are similar to those without SOC; in particular,
biaxial tensile strain has the same qualitative effect.

\begin{figure}[t]
\includegraphics[angle=0,width=1.0\textwidth,center]{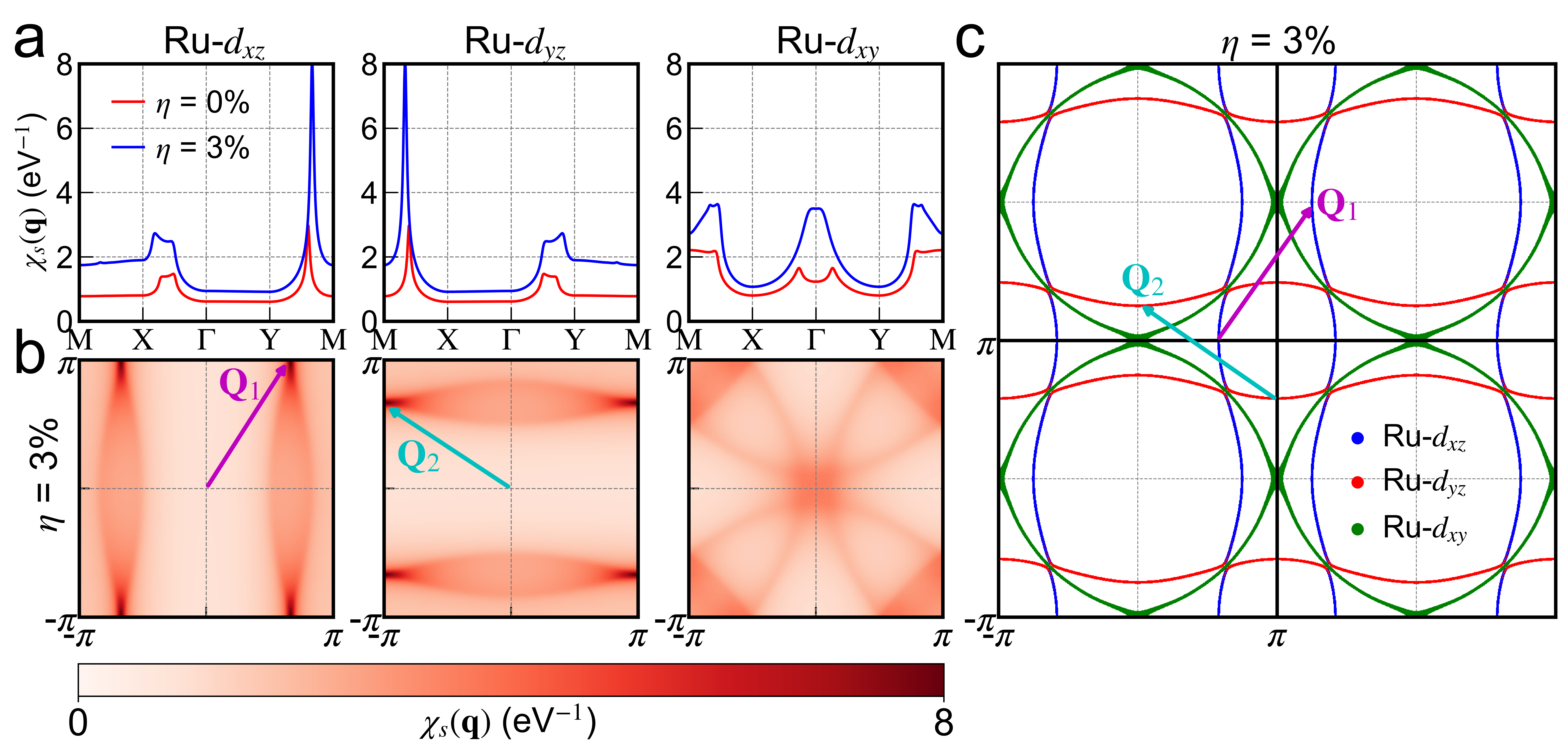}
\caption{\label{fig_chi} \textbf{Susceptibility.}
  (a) Orbital-resolved spin susceptibility $\chi_{s}(\mathbf{q})$ of Sr$_2$RuO$_4$ along the high-symmetry $\textbf{q}$ path. The red line shows the unstrained result $(\eta = 0\%)$ and the blue line shows the results under 3\% tensile strain. (b) Orbital-resolved spin susceptibility $\chi_{s}(\mathbf{q})$ of Sr$_2$RuO$_4$ under 3\% biaxial tensile strain in the 2D Brillouin zone. In the Ru-$d_{xz}$/$d_{yz}$ derived $\chi_s(\textbf{q})$, the two peak positions are marked by the vectors $\textbf{Q}_1$ and $\textbf{Q}_2$, respectively. (c) Orbital-projected Fermi surface of Sr$_2$RuO$_4$ under 3\% biaxial tensile strain, displayed over the extended Brillouin zone. In (b), the peak positions $\textbf{Q}_1$ and $\textbf{Q}_2$ correspond to the Fermi surface nesting vectors associated with the Ru-$d_{xz}$ and Ru-$d_{yz}$ orbitals, respectively.}
\end{figure}

Furthermore, we study why biaxial strain more substantially enhances
the superconducting gaps on the Ru-$d_{xz}$/$d_{yz}$ orbitals than
that on the Ru-$d_{xy}$ orbital in
Sr$_2$RuO$_4$. Fig.~\ref{fig_chi}(a) compares the orbital-resolved
spin susceptibility $\chi_s(\textbf{q})$ of Sr$_2$RuO$_4$ under
ambient conditions and under 3\% biaxial strain without SOC. We find
that while biaxial strain strengthens spin fluctuations in all three
Ru-$t_{2g}$ orbitals, the enhancement of $\chi_s$ is substantially
stronger for Ru-$d_{xz}$/$d_{yz}$ orbitals due to the pronounced peaks
along the Y/X$\to$M path. To see these peaks more clearly, we show the
2D color map of the orbital-resolved $\chi_s(\textbf{q})$ in
Fig.~\ref{fig_chi}(b), in which the vectors $\textbf{Q}_1$ and
$\textbf{Q}_2$ highlight the peak positions. Moreover, we find that
these peaks are driven by Fermi-surface nesting on the
$\alpha$/$\beta$ sheets. Fig.~\ref{fig_chi}(c) shows the Fermi surface
of Sr$_2$RuO$_4$ in the extended Brillouin zone. $\textbf{Q}_1$ and
$\textbf{Q}_2$ connect a large portion of the $\alpha$ and $\beta$
Fermi sheets, respectively. Fermi surface nesting at $\textbf{Q}_1$
and $\textbf{Q}_2$ more substantially enhances the spin fluctuations
on Ru-$d_{xz}$/$d_{yz}$ orbitals, and by extension the superconducting
gap on the $\alpha$/$\beta$ sheets. The Fermi surface nesting picture
is robust when SOC is included in the calculations (see Supplementary
Fig. 8 in Supplementary Note 7).

\section*{Discussion}

Before concluding, we make a few comments:

1. Experimental signatures of TRSB superconductivity have been reported in bulk Sr$_2$RuO$_4$~\cite{Luke1998,PhysRevLett.97.167002,Grinenko2021}. In our calculations, we identify a substantial interaction region in which a robust near-degenerate pair of extended-$s'$ and $d_{x^2-y^2}$ states is the leading superconducting instability, suggesting the possibility of the $s'+id$ TRSB state. However, the quantitative boundary of that interaction region---set by the critical interaction strength and the critical strain---depends on the computational details, including the exchange-correlation functional, the crystal structure (DFT-optimized or experimentally determined), and the resulting electronic structure. Our main calculations on Sr$_2$RuO$_4$ are fully first-principles: both the crystal structure and electronic structure are obtained from DFT, with no experimental input.


2. With the development of pulsed-laser deposition and molecular beam epitaxy~\cite{PhysRevLett.116.197003,doi:10.1073/pnas.1921713117,Garcia2020}, biaxial strain on Sr$_2$RuO$_4$ can be applied via epitaxial thin films. The experimental lattice constant of Sr$_2$RuO$_4$ is 3.87~\AA~\cite{HUANG1994355}.
Commercially available oxide substrates DyScO$_3$ and GdScO$_3$ have nominal tensile lattice mismatches with Sr$_2$RuO$_4$ of about 1.8\% and 2.5\%, respectively~\cite{UECKER20082649}. Alternatively, $c$-axis compression can also be used to induce biaxial tensile strain on Sr$_2$RuO$_4$ through the transverse elastic response~\cite{Jerzembeck2022}.

3. The proposed $s'+id$ state has distinct consequences for the
quasiparticle spectrum and topology. The form factors
$f_{s'}(\mathbf{k}) = \cos k_x + \cos k_y$ and $f_d(\mathbf{k}) = \cos
k_x - \cos k_y$ both vanish at $(k_x,k_y) =
\left(\pm\frac{\pi}{2},\pm\frac{\pi}{2}\right)$. These common zeros
lie on the diagonal lines and close to the calculated Fermi surface,
but do not intersect it, yielding a nodeless superconducting
gap. Experimentally, quasiparticle interference measurements identify
nodes or deep minima near the diagonals on the $\alpha$ and $\beta$
sheets~\cite{doi:10.1073/pnas.1916463117}. These measurements provide
a benchmark for comparing the gap structure on individual Fermi
sheets. In addition, although $s'+id$ breaks time-reversal symmetry,
it preserves the combined symmetry $C_{4z}\mathcal{T}$. This symmetry
forces the Chern number of the fully gapped two-dimensional state to
vanish, so there are no corresponding chiral edge modes. The absence
of chiral edge modes in Sr$_2$RuO$_4$ is consistent with the available
experiments~\cite{PhysRevB.72.012504,PhysRevB.81.214501,PhysRevB.76.014526}.

4. Ultrasound measurements have reported a discontinuity in the shear elastic modulus $c_{66}$ at the superconducting transition in Sr$_2$RuO$_4$~\cite{Ghosh2021,Benhabib2021}. In a tetragonal crystal, the $s'$–$d$ bilinear transforms as $B_{1g}$ and therefore couples to the strain associated with $(c_{11}-c_{12})/2$~\cite{Ghosh2021,Benhabib2021,Jerzembeck2024}. The measured elastic response can also depend on residual strain and the resulting symmetry lowering. In particular, a background $B_{2g}$ shear strain allows an otherwise quadratic strain–condensate coupling to generate a linear coupling between shear fluctuations and the superconducting amplitude, providing a possible route to a $c_{66}$ discontinuity.

5. The response to strain provides symmetry-resolved constraints on the proposed $s'+id$ state. Uniaxial strain along $\langle100\rangle$ contains a $B_{1g}$ component that couples linearly to $\Delta_{s'}^*\Delta_d+\mathrm{c.c.}$, mixing the two pairing channels at quadratic order. At exact degeneracy, this coupling produces a cusp-like contribution to $T_c$; finite splitting between the channels rounds this contribution, allowing a smooth response consistent with the absence of a resolved cusp in low-strain measurements~\cite{PhysRevB.98.094521}. The state appearing at $T_c$ is generally a real mixture, with TRSB potentially developing at a lower temperature, qualitatively consistent with the transition splitting reported by $\mu$SR~\cite{Grinenko2021}. Uniaxial strain along $\langle110\rangle$ contains a $B_{2g}$ component that cannot induce this bilinear mixing, so no analogous symmetry-required cusp is expected. Separate superconducting and TRSB transitions remain possible because symmetry-preserving and higher-order strain couplings can shift the two pairing temperatures differently. Thermodynamic measurements under uniaxial stress place bounds on the signature of any lower transition~\cite{Li2021HeatCapacity,Jerzembeck2024}. In contrast, equal biaxial tensile strain preserves tetragonal symmetry and does not induce bilinear mixing between the two channels. 

6. Hydrostatic pressure offers a complementary probe of the proposed pairing mechanism. In Sr$_2$RuO$_4$, hydrostatic pressure can change the orbital dispersions and interaction strengths while preserving the $C_4$ relation between Ru-$d_{xz}$ and Ru-$d_{yz}$ orbitals. In the absence of interorbital hybridization and pair hopping, these changes leave the extended-$s'$ and $d_{x^2-y^2}$ pairing eigenvalues exactly degenerate. If the terms that lift the degeneracy remain weak under pressure, the two channels can stay close in pairing strength even as $T_c$ shifts. This scenario is consistent with the observation that $T_{\mathrm{TRSB}}$ tracks $T_c$ within experimental resolution under hydrostatic pressure~\cite{Grinenko2021HydrostaticPressure}.

In summary, in a two-orbital $d_{xz}/d_{yz}$ model on a square
lattice, when interorbital hybridization and pair hopping are absent,
an orbital-resolved $[U(1)\times U(1)]\rtimes C_4$ symmetry ensures
that the intraband pairing eigenvalues occur in exactly degenerate
pairs at any interaction strength. Restoring these terms lifts the
degeneracy only weakly, leaving the pairing states nearly degenerate
over a broad range of interaction strengths. Combining
first-principles electronic structure calculations with RPA, we find
robust near-degeneracy between the extended-$s'$ and $d_{x^2-y^2}$
pairing channels in Sr$_2$RuO$_4$. Biaxial tensile strain enhances
spin fluctuations more strongly on the
Ru-$d_{xz}/d_{yz}$-derived $\alpha$ and $\beta$ Fermi sheets due to
Fermi surface nesting, and thus
increases the relative gap weight on those sheets. As a result,
strain substantially broadens the range of interaction strengths over
which the near-degenerate states are the two leading pairing
instabilities. Ginzburg--Landau analysis shows that this
near-degeneracy creates favorable conditions for the formation of a
TRSB $s'+id$ superconducting state.  Our results establish a
microscopic mechanism for robust near-degeneracy between pairing
states of distinct irreducible representations, suggesting a possible
route to TRSB superconductivity in Sr$_2$RuO$_4$ and other
unconventional superconductors.


\section*{Methods}

\def\p{\partial}
\def\a{\alpha}
\def\b{\beta}
\def\lg{\left\langle}
\def\rg{\right\rangle}
\def\d{\mathrm{d}}
\def\f{\mathbf{f}}
\def\g{\mathbf{g}}
\def\x{\mathbf{x}}
\def\w{\wedge}
\def\q{\mathbf{q}}
\def\k{\mathbf{k}}
\def\n{\nabla}
\def\e{\mathrm{e}}
\def\ep{\mathrm{\varepsilon}}
\def\ra{\rightarrow}
\def\R{\mathbf{R}}
\def\G{\mathbf{G}}
\def\ll{\left|}
\def\rr{\right|}
\def\[{\begin{equation}\begin{aligned}}
\def\]{\end{aligned}\end{equation}}
\def\beq{\begin{equation}}
\def\eeq{\end{equation}}
\def\bma{\begin{bmatrix}}
\def\ema{\end{bmatrix}}
\def\kg{\text{ }}

\subsection*{First-Principles Calculations}

We perform DFT~\cite{PhysRev.136.B864,PhysRev.140.A1133} calculations, as implemented in VASP~\cite{RevModPhys.64.1045,PhysRevB.54.11169} with the projector augmented wave (PAW) method~\cite{PhysRevB.59.1758}. We use the generalized gradient approximation (GGA) with Perdew-Burke-Ernzerhof parametrization~\cite{PhysRevLett.77.3865} for the exchange-correlation functional. We use an energy cutoff of 600 eV. We employ the conventional tetragonal cell of Sr$_2$RuO$_4$ to perform the atomic relaxation and self-consistent calculation. The $\textbf{k}$-mesh is $12\times 12\times 4$. The convergence criteria for total energy, atomic force and pressure are set to 10$^{-6}$ eV, 10 meV/\AA, and 0.1 kbar, respectively.

To simulate the biaxial tensile strain, we first optimize the crystal structure to obtain the fully relaxed in-plane lattice constants $a$ = $b = a_0$. A biaxial tensile strain $\eta$ is then applied by fixing the in-plane lattice constants to $(1+\eta)a_0$, while optimizing the lattice constant $c$ and the internal atomic positions.  

\subsection*{RPA without SOC}

\subsubsection*{The low-energy effective models}

We employ maximally localized Wannier functions~\cite{RevModPhys.84.1419,MOSTOFI2008685} to obtain the low-energy effective models using Ru-$d_{t_{2g}}$ orbitals as the basis, by fitting the DFT-calculated band structures. We construct the effective models for Sr$_2$RuO$_4$ without strain and under different biaxial tensile strains up to $\eta = 3\%$. The comparison between DFT and Wannier band structures of Sr$_2$RuO$_4$ under different biaxial tensile strains is shown in Supplementary Fig. 4 of Supplementary Note 3. All the low-energy models can be compactly written as:
\[\label{eq:0}
\hat{H} = \hat{H}_0 + \hat{H}_{\rm{int}} 
\]
where
\[\label{eq:01}
\hat{H}_0 = \sum_{\textbf{k} s} \hat{\Psi}_{\textbf{k} s}^{\dagger}\mathcal{H}_0(\textbf{k})\hat{\Psi}_{\textbf{k} s}
\]
and $\hat{\Psi}_{\textbf{k} s}^{\dagger} = (\hat{c}^{\dagger}_{\k,xz,s}, \hat{c}^{\dagger}_{\k, yz, s}, \hat{c}^{\dagger}_{\k, xy, s})$ in which $\hat{c}_{\k \nu s}^{\dagger}$ is the creation operator for an electron in the orbital $\nu= d_{xz}, d_{yz}, d_{xy}$ with momentum $\k$ and spin $s$. For $\hat{H}_{\rm{int}}$, we use the full Slater-Kanamori-type interaction for multi-orbital systems~\cite{10.1143/PTP.30.275}:
\begin{eqnarray}
  \label{eq:int}  \nonumber \hat{H}_{\rm{int}} = U\sum_{i,\nu}\hat{n}_{i \nu\uparrow}\hat{n}_{i \nu \downarrow} + \sum_{i, \nu < \nu' s s'}(U'-J_H\delta_{s s'}) \hat{n}_{i \nu s} \hat{n}_{i \nu' s'}  \\
 -J_{H}\sum_{i, \nu < \nu'} \left(  \hat{c}^{\dagger}_{i \nu \downarrow}\hat{c}^{\dagger}_{i \nu' \uparrow}\hat{c}_{i \nu' \downarrow}\hat{c}_{i \nu \uparrow} + \textrm{h.c.} \right)
 -J_{\textrm{ph}}\sum_{i, \nu < \nu'} \left( \hat{c}^{\dagger}_{i \nu \downarrow}\hat{c}^{\dagger}_{i \nu \uparrow}\hat{c}_{i \nu' \downarrow}\hat{c}_{i \nu' \uparrow} + \textrm{h.c.}\right)
\end{eqnarray}
where $i$ labels a site and $s$ is spin. $\nu$ labels an atomic orbital ($\nu = d_{xz}, d_{yz}, d_{xy}$). `h.c.' means Hermitian conjugate. $U$ and $U'$ are the intraorbital and interorbital interaction strengths. $J_{H}$ is the Hund's coupling and $J_{\textrm{ph}}$ is the pair-hopping amplitude. The interaction Eq.~(\ref{eq:int}) has spin SU(2) symmetry. The first line of Eq.~(\ref{eq:int}) contains the density–density terms, and the second contains the spin-flip and pair-hopping terms. Throughout our calculations, we set $U'=U-2J_{H}$. We set the in-plane lattice constants $a=b$ to be 1 throughout. We provide the Hamiltonian in the Wannier basis $\mathcal{H}_0(\textbf{R})$ in the Supplementary file \texttt{214-HR.zip}. Via a Fourier transform $\mathcal{H}_0(\k) = \sum_{\mathbf{R}}\mathcal{H}_0(\mathbf{R})e^{i\k\cdot \mathbf{R}}$, we obtain $\mathcal{H}_0(\k)$. We use a $\Gamma$-centered \textbf{k}-mesh of $12\times 12$ to sample the two-dimensional Brillouin zone, giving 169 real-space lattice vectors $\mathbf{R}$ and $|R_x|\le 6$ and $|R_y|\le 6$. 

\subsubsection*{Susceptibility}

We set the Boltzmann constant $k_B$ and the reduced Planck constant
$\hbar$ to be 1 throughout.  For $\mathcal{H}_0(\textbf{k})$ obtained
by fitting to the DFT-calculated band structure, the corresponding
bare Green's function is defined as:
\[\label{eq:8}
G_0(k)_{ll'} = \sum_{p}\frac{(a_{\k})_{l p}(a_{\k})^{\ast}_{l' p}}{i \omega_{n} - (\ep_{\k})_p + \mu}
\]
where $l$ is an orbital index. $a_\k$ is the orbital-to-band transformation matrix that diagonalizes $\mathcal{H}_0(\k)$. $(\ep_{\k})_p$ is the $p$-th eigenvalue of $\mathcal{H}_0(\k)$. $\mu$ is the chemical potential that corresponds to the band structure $\{(\ep_{\k})_p\}$ and is determined by the total occupancy.
For a multi-orbital noninteracting model $\mathcal{H}_0(\textbf{k})$, the bare susceptibility is defined as~\cite{PhysRevB.101.060504}:
\[\label{eq:11}
\chi_0(q)_{l_1l_2,l_3l_4}&=-\sum_k [G_0(k+q)]_{l_1l_3}[G_0(k)]_{l_4l_2}\\
\]
where $q=(\q, \Omega_m)$ and $k=(\k, \omega_n)$ are four-component vectors. $\Omega_m = 2m\pi T$ is a bosonic frequency and $\omega_n = (2n+1)\pi T$ is a fermionic frequency. $T$ is the temperature and the summation $\sum_k=\frac{T}{N_\k}\sum_{\k,\omega_n}$. For the noninteracting Green's function $G_0$, the summation over $\omega_n$ can be analytically performed and we obtain:
\[\label{eq:11aa}
\chi_0(q)_{l_1l_2,l_3l_4}= -\frac{1}{N_\k}\sum_\k\sum_{n,n'}(a_{\k+\q})_{l_1 n}(a_{\k+\q})^{\ast}_{l_3 n }
	(a_{\k})_{l_4 n'}(a_{\k})^{\ast}_{ l_2 n'}\frac{n_F[(\ep_{\k+\mathbf{q}})_{n}]-n_F[(\ep_\k)_{n'}]}{(\ep_{\k+\mathbf{q}})_{n}-i\Omega_m-(\ep_\k)_{n'}}
\]
where $n_F(\varepsilon) = \left[e^{(\varepsilon - \mu)/T}+1\right]^{-1}$ is the Fermi-Dirac distribution function. If $\Omega_m = 0$, we get the static susceptibility $\chi_0(\q)=\chi_0(\q,\Omega_m=0)$:
\[\label{eq:11a}
\chi_0(\textbf{q})_{l_1l_2,l_3l_4}=-\frac{1}{N_\k}\sum_\k\sum_{n,n'}(a_{\k+\q})_{l_1 n}(a_{\k+\q})^{\ast}_{l_3 n }
	(a_{\k})_{l_4 n'}(a_{\k})^{\ast}_{ l_2 n'}\frac{n_F[(\ep_{\k+\mathbf{q}})_{n}]-n_F[(\ep_\k)_{n'}]}{(\ep_{\k+\mathbf{q}})_{n}-(\ep_\k)_{n'}}
\]

The above bare static susceptibility is a four-index tensor. The orbital-diagonal component for orbital $\nu$ is defined as~\cite{Graser_2009,PhysRevB.95.174504}:
\[\label{eq:13}
\chi_0^{\nu}(\textbf{q}) \equiv [\chi_0(\textbf{q})]_{\nu\nu,\nu\nu}
\]
where $l_1=l_2=l_3=l_4=\nu$.


Next we construct the spin and charge susceptibilities. Throughout this section, the tensor multiplication of two four-index tensors $C=AB$ is defined as follows:
\[\label{eq:9}C_{ij,kl} = (AB)_{ij,kl} = \sum_{m,n}A_{ij,mn}B_{mn,kl}.
\]
where both $A$ and $B$ are four-index tensors. The spin and charge susceptibilities within the RPA method are defined as~\cite{YANASE20031,Graser_2009,PhysRevLett.123.247001}:
\[\label{eq:12}
\chi_{s}(\q) &= [I- \chi_0(\q)U_s]^{-1}\chi_{0}(\q)
\]
\[
\label{eq:chi_c}
\chi_{c}(\q) &= [I+ \chi_0(\q)U_c]^{-1}\chi_{0}(\q)
\]
where the $U$-matrices take the form of~\cite{PhysRevB.101.060504}:
\[\label{eq:14}
\begin{aligned}
(U_s)_{l_1 l_2 l_3 l_4}&= \begin{cases}U & l_1=l_2=l_3=l_4 \\
U^{\prime} & l_1=l_3 \neq l_2=l_4 \\
J_{H} & l_1=l_2 \neq l_3=l_4 \\
J_{\rm{ph}} & l_1=l_4 \neq l_2=l_3\end{cases} \\
(U_c)_{l_1 l_2 l_3 l_4}&= \begin{cases}U & l_1=l_2=l_3=l_4 \\
-U^{\prime}+2 J_{H} & l_1=l_3 \neq l_2=l_4 \\
2 U^{\prime}-J_{H} & l_1=l_2 \neq l_3=l_4 \\
J_{\rm{ph}} & l_1=l_4 \neq l_2=l_3\end{cases}
\end{aligned}
\]
where $l_i$ $(i=1,2,3,4)$ labels an orbital.  All the other entries of
$U_c$, $U_s$ are zero.  The derivation of Eq.~(\ref{eq:14}) based on
the Hamiltonian Eq.~(\ref{eq:int}) can be found in
Ref.~\cite{xia2025sensitive}.  In this work, we choose $U' = U
-2J_{H}$ and $J_H = J_{\textrm{ph}}$ unless otherwise specified. For
the material-specific Sr$_2$RuO$_4$ calculations, we use
$J_{H}=0.10U$.  We also test other $J_{H}/U$ ratios and find that the
key results do not qualitatively change (see Supplementary Fig. 9 of
Supplementary Note 8).

\subsubsection*{\label{sec:RPA}Pairing Potential}

Based on the charge and spin susceptibilities, we build an effective pairing potential for subsequent linearized gap equation calculations~\cite{PhysRevB.31.4403,YANASE20031,Graser_2009,RevModPhys.84.1383,PhysRevLett.123.247001,PhysRevB.101.060504}. The effective pairing potential in the
singlet (s) or triplet (t) channel is given by (``s'' for $+$ and ``t'' for $-$)~\cite{Graser_2009}
\[\label{eq:15}
V^{\rm{s/t}}(\k,\k') &= \frac{1}{2}[V(\k,\k') \pm V(\k,-\k')]
\]
where
\[\label{eq:16}
V_{m_1 m_2, n_1 n_2}\left(\k, \k^{\prime}\right)=\operatorname{Re}\left[\sum_{l_1l_2l_3l_4} (a_{\k})^*_{l_2 m_1}(a_{-\k})^*_{l_3 m_2} \mathcal{V}_{l_1l_2,l_3l_4}(\k,\k') (a_{\k^{\prime}})_{l_1 n_1}  (a_{-\k^{\prime}})_{l_4 n_2} \right] 
\]
with
\[\label{eq:17}
\mathcal{V}_{l_1l_2, l_3l_4}(\k,\k')=
\left\{\begin{aligned}
    \frac{1}{2}\left[U_s+U_c+3 {U_s} \chi_s\left(\k-\k'\right) U_s-{U_c} \chi_c \left(\k-\k'\right) U_c\right]_{l_1l_2,l_3l_4} \quad &\text{for singlet}\\
    -\frac{1}{2}\left[ {U_s} \chi_s\left(\k-\k'\right) U_s+{U_c} \chi_c \left(\k-\k'\right) U_c\right]_{l_1l_2, l_3l_4} \quad &\text{for triplet}
\end{aligned}\right.
\]
We list the outgoing band pair first and the incoming band pair second. The orbital tensor $\mathcal{V}_{l_1l_2,l_3l_4}$ retains the particle–hole index grouping of Eq.~\eqref{eq:17}; its outgoing Cooper-pair legs are $(l_2,l_3)$, and its incoming legs are $(l_1,l_4)$.


\subsubsection*{Linearized Gap Equation}

The linearized gap equation for a general multi-orbital system is~\cite{PhysRevB.95.174504,PhysRevLett.129.077002}:
\[\label{eq:18}
\lambda\Delta_m(\k) = - \frac{1}{\Omega_{\mathrm{BZ}}}\sum_{n} \int_{FS_n} d\textbf{k}'_{\parallel}\frac{1}{|\textbf{v}_n(\k')|}\Gamma_{mn}(\k, \k')\Delta_n(\k')
\]
Here, $FS_n$ denotes the $n$-th Fermi-surface contour, and $d\textbf{k}'_{\parallel}$ is its positive arc-length element. An energy window $\xi_c$ is used to sample that contour numerically. $\Omega_{\mathrm{BZ}}$ is the Brillouin zone volume. $\textbf{v}_n(\k')$ is the Fermi velocity at the momentum $\k'$ of the $n$-th Fermi surface sheet. $\lambda$ is the superconducting eigenvalue. The effective pairing potential is:
\begin{equation}
\label{eqn:Gamma}  
  \Gamma_{mn}(\k, \k') = V^{\rm{s}/\rm{t}}_{mm,nn}(\k, \k')
\end{equation}
where we focus on the intraband pairing (see Eqs.~(\ref{eq:15})-(\ref{eq:17})). $\Delta_m(\k)$ is the gap function of the $m$-th Fermi surface sheet. With a discrete $\k$-mesh, Eq.~(\ref{eq:18}) is reduced to an eigenvalue problem:
\[\label{eq:19a}
\lambda \Delta_m(\k) = \sum_{n \k'} M_{mn}(\k,\k')
 \Delta_n(\k')
\]
where the matrix $M_{mn}(\k,\k')$ is:
\[\label{eq:20}
M_{mn}(\k,\k') = -\frac{1}{(2\pi)^2}\frac{l_n(\k')}{|\textbf{v}_n(\k')|}\Gamma_{mn}(\k,\k')
\]
where $l_{n}(\k')$ is the length element at $\k'$ grid of the $n$-th Fermi surface sheet and $\textbf{v}_n(\k')$ is the Fermi velocity of the $n$-th energy band at $\k'$. All momenta $\k$ are constrained close to the Fermi surface such that $|\varepsilon_{n\k} - \mu| \le \xi_c$ where $\mu$ is the chemical potential and $\xi_c$ is an energy cutoff. $\lambda$ is the eigenvalue, which is real. The largest eigenvalue corresponds to the leading superconducting instability. 

In this work, for the linearized gap equation calculations, we use a $\k$-mesh of $200\times 200\times1$ to sample the 2D square Brillouin zone and $\xi_c = $ 1 meV. The temperature $T$ is set at 11.6 K. For RPA calculations, we find 1684 and 1940 $\k$ points on the Fermi surface for unstrained ($\eta$ = 0\%) and biaxially strained ($\eta$ = 3\%) systems, respectively. 

\subsection*{RPA with SOC}

Throughout this subsection, we use the four-index convention of Ref.~\cite{PhysRevB.97.060510}.

\subsubsection*{The low-energy effective model}

We add the atomic SOC term $\hat{H}_{\mathrm{SOC}} = \xi_{\mathrm{SOC}} \,\hat{\mathbf{L}}\cdot\hat{\mathbf{S}}$ to the Wannier Hamiltonian $\hat{H_0}$~\cite{PhysRevB.65.220502,PhysRevB.94.224507}. We order the six basis states by pseudospin block:
\[
\label{eq:basis}
\{d_{xz \uparrow},\ d_{yz \uparrow},\ d_{xy \downarrow},\ d_{xz \downarrow},\ d_{yz \downarrow},\ d_{xy \uparrow}\},
\]
where the first index labels the atomic orbital $l$ and the second index labels the physical spin $s = \uparrow, \downarrow$. In this basis, the explicit matrix form of $\hat{H}_{\mathrm{SOC}}$ is block diagonal,
\begin{equation}
\hat{H}_{\mathrm{SOC}} =
\begin{pmatrix}
\hat{H}^{\uparrow}_{\mathrm{SOC}} & 0\\
0 & \hat{H}^{\downarrow}_{\mathrm{SOC}}
\end{pmatrix},
\label{eq:24}
\end{equation}
The two $3\times3$ blocks act on the pseudospin-up subspace $\{d_{xz \uparrow}, d_{yz\uparrow}, d_{xy\downarrow}\}$ and the pseudospin-down subspace $\{d_{xz\downarrow}, d_{yz\downarrow}, d_{xy\uparrow}\}$, respectively, and can be written uniformly as~\cite{PhysRevLett.123.247001}
\begin{equation}
\hat{H}_{\mathrm{SOC}}^{\sigma} = \frac{\xi_{\mathrm{SOC}}}{2}
\begin{pmatrix}
0 & -i\sigma & i\\
i\sigma & 0 & -\sigma\\
-i & -\sigma & 0
\end{pmatrix},
\qquad \sigma = \pm 1.
\label{eq:24a}
\end{equation}
where $\xi_{\mathrm{SOC}}$ denotes the atomic SOC strength. We use $\xi_{\mathrm{SOC}} = 100$ meV for Sr$_2$RuO$_4$ calculations. In this basis, the physical spin of the pseudospin-$\sigma$ block is fixed by the orbital: $s = \sigma$ for $l = xz, yz$, and $s = -\sigma$ for $l = xy$.

In the presence of SOC, spin is no longer a good quantum number, and the single-particle eigenstates of the tight-binding model $\hat{H}_0 + \hat{H}_{\mathrm{SOC}}$ in the momentum basis become spin-orbital entangled~\cite{PhysRevLett.112.127002}. Since Sr$_2$RuO$_4$ possesses both time-reversal and spatial inversion symmetry, the Bloch eigenstates even in the presence of SOC remain doubly degenerate at every momentum $\mathbf{k}$ (Kramers degeneracy). Following Refs.~\cite{PhysRevB.97.060510,PhysRevLett.123.247001}, we label the two members of each Kramers doublet by the pseudospin index $\sigma = \uparrow, \downarrow$, such that the band dispersion $(\varepsilon_{\mathbf{k}})_{n\sigma}$ is independent of $\sigma$. The transition matrix $(a_{\mathbf{k}})_{ls,n\sigma}$ diagonalizes $\hat{H}_0 + \hat{H}_{\mathrm{SOC}}$ in the momentum basis and transforms the field operators as:
\begin{equation}
\hat{c}_{\mathbf{k},ls} = \sum_{n\sigma} (a_{\mathbf{k}})_{ls,n\sigma} \hat{c}_{\mathbf{k},n\sigma},
\label{eq:25}
\end{equation}
where $\hat{c}_{\mathbf{k},ls}$ annihilates an electron with orbital $l$ and physical spin $s$, and $\hat{c}_{\mathbf{k},n\sigma}$ annihilates a quasiparticle in band $n$ with pseudospin $\sigma$. Since the Hamiltonian is block diagonal in the basis of Eq.~(\ref{eq:basis}), the transition matrix $(a_{\mathbf{k}})_{ls,n\sigma}$ is block diagonal as well, with each $3\times3$ block $\sigma$ acting on the orbital subspace $l \in \{xz, yz, xy\}$. In the absence of SOC, grouping the basis states by physical spin recovers the spin-independent orbital-to-band transformation used in Eqs.~(\ref{eq:8})--(\ref{eq:11a}).

\subsubsection*{Susceptibility}

We first write the bare Green's function in the orbital and physical-spin basis. To distinguish the Matsubara index from the band index $n$, we use $\omega_j=(2j+1)\pi T$:
\begin{equation}
[G_0(\mathbf{k},i\omega_j)]^{ls}_{l's'}
=\sum_{n,\sigma}
\frac{(a_{\mathbf{k}})_{ls,n\sigma}(a_{\mathbf{k}})^*_{l's',n\sigma}}
{i\omega_j-(\varepsilon_{\mathbf{k}})_{n\sigma}+\mu}.
\label{eq:26}
\end{equation}
In the convention of Ref.~\cite{PhysRevB.97.060510}, the row and column of the susceptibility matrix are the composite pairs $(1,2)$ and $(3,4)$, respectively. The bare bubble contains the contraction $-[G_0(k+q)]_{23}[G_0(k)]_{41}$, where $k$ and $q$ include the Matsubara frequencies. Taking the static limit gives
\begin{equation}
\begin{aligned}
\chi_0(\mathbf{q})^{l_1s_1 l_2s_2}_{l_3s_3 l_4s_4}
&=-\frac{1}{N_k}\sum_{\mathbf{k}}\sum_{n,n'}\sum_{\sigma,\sigma'}
(a_{\mathbf{k}+\mathbf{q}})_{l_2s_2,n\sigma}
(a_{\mathbf{k}+\mathbf{q}})^*_{l_3s_3,n\sigma}\\
&\quad\times
(a_{\mathbf{k}})_{l_4s_4,n'\sigma'}
(a_{\mathbf{k}})^*_{l_1s_1,n'\sigma'}
\frac{n_F[(\varepsilon_{\mathbf{k}+\mathbf{q}})_{n\sigma}]
      -n_F[(\varepsilon_{\mathbf{k}})_{n'\sigma'}]}
     {(\varepsilon_{\mathbf{k}+\mathbf{q}})_{n\sigma}
      -(\varepsilon_{\mathbf{k}})_{n'\sigma'}}.
\end{aligned}
\label{eq:27}
\end{equation}
The transformation is block diagonal in pseudospin, so the bubble can be nonzero only if $\sigma_3=\sigma_2$ and $\sigma_4=\sigma_1$. Writing $(a_{\mathbf{k}})_{l\sigma,n}\equiv(a_{\mathbf{k}})_{ls,n\sigma}$ with the orbital-dependent spin assignment above, and $(\varepsilon_{\mathbf{k}})_n\equiv(\varepsilon_{\mathbf{k}})_{n\sigma}$ by Kramers degeneracy, we obtain
\begin{equation}
\begin{aligned}
\chi_0(\mathbf{q})^{l_1\sigma_1 l_2\sigma_2}_{l_3\sigma_2 l_4\sigma_1}
&=-\frac{1}{N_k}\sum_{\mathbf{k}}\sum_{n,n'}
(a_{\mathbf{k}+\mathbf{q}})_{l_2\sigma_2,n}
(a_{\mathbf{k}+\mathbf{q}})^*_{l_3\sigma_2,n}\\
&\quad\times
(a_{\mathbf{k}})_{l_4\sigma_1,n'}
(a_{\mathbf{k}})^*_{l_1\sigma_1,n'}
\frac{n_F[(\varepsilon_{\mathbf{k}+\mathbf{q}})_n]
      -n_F[(\varepsilon_{\mathbf{k}})_{n'}]}
     {(\varepsilon_{\mathbf{k}+\mathbf{q}})_n
      -(\varepsilon_{\mathbf{k}})_{n'}}.
\end{aligned}
\label{eq:27a}
\end{equation}

We first define the Slater--Kanamori interaction tensor $\mathcal U$ in the physical-spin basis. For either physical spin $s$, with $\bar s=-s$, its nonzero elements are~\cite{PhysRevB.97.060510}
\begin{equation}
\begin{aligned}
\mathcal U^{l_1s l_2s}_{l_3\bar s l_4\bar s}
&=
\begin{cases}
U & l_1=l_2=l_3=l_4,\\
U' & l_1=l_2\ne l_3=l_4,\\
J_{\mathrm{ph}} & l_1=l_3\ne l_2=l_4,\\
J_H & l_1=l_4\ne l_2=l_3,
\end{cases}\\
\mathcal U^{l_1s l_2\bar s}_{l_3\bar s l_4s}
&=
\begin{cases}
-U & l_1=l_2=l_3=l_4,\\
-J_H & l_1=l_2\ne l_3=l_4,\\
-J_{\mathrm{ph}} & l_1=l_3\ne l_2=l_4,\\
-U' & l_1=l_4\ne l_2=l_3,
\end{cases}\\
\mathcal U^{l_1s l_2s}_{l_3s l_4s}
&=
\begin{cases}
U'-J_H & l_1=l_2\ne l_3=l_4,\\
-U'+J_H & l_1=l_4\ne l_2=l_3.
\end{cases}
\end{aligned}
\label{eq:28}
\end{equation}
All other physical-spin entries vanish. We set $U'=U-2J_H$ and $J_{\mathrm{ph}}=J_H$ unless otherwise specified. We express $\mathcal U$ in the pseudospin basis by relabeling each of its four indices separately: $s_i=\sigma_i$ for $l_i=xz,yz$ and $s_i=-\sigma_i$ for $l_i=xy$. We use $\chi_0$ in the same pseudospin basis. In this basis, the generalized static susceptibility is
\begin{equation}
\chi(\mathbf{q})=
\bigl[I+\chi_0(\mathbf{q})\mathcal U\bigr]^{-1}\chi_0(\mathbf{q}),
\label{eq:28a}
\end{equation}
where the matrix products contract the lower index pair of the first tensor with the upper index pair of the second. The plus sign follows from the joint convention for $\chi_0$ and $\mathcal U$ in Ref.~\cite{PhysRevB.97.060510}.

\subsubsection*{Pairing potential}

Let $a,b,c,d$ denote composite orbital--pseudospin indices. The outgoing legs $a,b$ carry momenta $\mathbf{k},-\mathbf{k}$, and the incoming legs $c,d$ carry momenta $-\mathbf{k}',\mathbf{k}'$, respectively. In this order, the static pairing vertex is~\cite{PhysRevB.97.060510}
\begin{equation}
\mathcal V^{ab}_{cd}(\mathbf{k},\mathbf{k}')
=\mathcal U^{ad}_{bc}
-\bigl[\mathcal U\chi(\mathbf{k}-\mathbf{k}')\mathcal U\bigr]^{ad}_{bc}
+\bigl[\mathcal U\chi(\mathbf{k}+\mathbf{k}')\mathcal U\bigr]^{ac}_{bd}
\label{eq:29}
\end{equation}

For intraband pairs, let $m$ and $n$ denote the outgoing and incoming bands, respectively, and let $\boldsymbol{\sigma}=(\sigma_a,\sigma_b,\sigma_c,\sigma_d)$ be the ordered pseudospin labels of the four legs. With $a=(l_a,\sigma_a)$ and likewise for $b,c,d$, the band projection is
\begin{equation}
V^{mn}_{\boldsymbol{\sigma}}(\mathbf{k},\mathbf{k}')
=\frac{1}{4}\operatorname{Re}\left[\sum_{l_a,l_b,l_c,l_d}
\mathcal V^{ab}_{cd}(\mathbf{k},\mathbf{k}')
(a_{\mathbf{k}})^*_{a,m}(a_{-\mathbf{k}})^*_{b,m}
(a_{-\mathbf{k}'})_{c,n}(a_{\mathbf{k}'})_{d,n} \right]
\label{eq:30}
\end{equation}
where $(a_{\mathbf{k}})_{a,m}$ is the block matrix element $(a_{\mathbf{k}})_{l_a\sigma_a,m}$ defined above.

We distinguish opposite-pseudospin pairing (OSP) and equal-pseudospin pairing (ESP). The intraband OSP sector allows an even-parity pseudospin singlet and an odd-parity pseudospin triplet with zero pseudospin projection. Following Ref.~\cite{PhysRevB.97.060510}, its symmetrized pairing potential is
\begin{equation}
V^{mn}_{\mathrm{OSP}}(\mathbf{k},\mathbf{k}')
= V^{mn}_{\uparrow\downarrow\downarrow\uparrow}(\mathbf{k},\mathbf{k}')
+ V^{mn}_{\downarrow\uparrow\uparrow\downarrow}(-\mathbf{k},-\mathbf{k}')- V^{mn}_{\uparrow\downarrow\uparrow\downarrow}(\mathbf{k},-\mathbf{k}')
- V^{mn}_{\downarrow\uparrow\downarrow\uparrow}(-\mathbf{k},\mathbf{k}')
\label{eq:311}
\end{equation}

Intraband ESP is odd-parity pseudospin-triplet pairing. In the basis $(\uparrow\uparrow,\downarrow\downarrow)$, its symmetrized pairing potential is
\begin{equation}
V^{mn}_{\mathrm{ESP}}(\mathbf{k},\mathbf{k}')
=
\begin{pmatrix}
V^{mn}_{\uparrow\uparrow\uparrow\uparrow}(\mathbf{k},\mathbf{k}') &
V^{mn}_{\uparrow\uparrow\downarrow\downarrow}(\mathbf{k},\mathbf{k}')\\
V^{mn}_{\downarrow\downarrow\uparrow\uparrow}(\mathbf{k},\mathbf{k}') &
V^{mn}_{\downarrow\downarrow\downarrow\downarrow}(\mathbf{k},\mathbf{k}')
\end{pmatrix} -
\begin{pmatrix}
V^{mn}_{\uparrow\uparrow\uparrow\uparrow}(\mathbf{k},-\mathbf{k}') &
V^{mn}_{\uparrow\uparrow\downarrow\downarrow}(\mathbf{k},-\mathbf{k}')\\
V^{mn}_{\downarrow\downarrow\uparrow\uparrow}(\mathbf{k},-\mathbf{k}') &
V^{mn}_{\downarrow\downarrow\downarrow\downarrow}(\mathbf{k},-\mathbf{k}')
\end{pmatrix}
\label{eq:EPS}
\end{equation}
The leading instabilities discussed in this work have even parity and belong to the OSP sector.

\subsubsection*{Linearized gap equation}

The OSP gap equation has the same form as Eqs.~(\ref{eq:18})--(\ref{eq:20}), with $\Gamma_{mn}(\mathbf{k},\mathbf{k}')$ replaced by $V^{mn}_{\mathrm{OSP}}(\mathbf{k},\mathbf{k}')$. On an inversion-symmetric momentum mesh, the even- and odd-parity OSP sectors can equivalently be treated using the kernels $\tfrac12[V^{mn}_{\mathrm{OSP}}(\mathbf{k},\mathbf{k}')\pm V^{mn}_{\mathrm{OSP}}(\mathbf{k},-\mathbf{k}')]$, respectively. For ESP, $V^{mn}_{\mathrm{ESP}}$ acts on the two-component gap $(\Delta_{\uparrow\uparrow},\Delta_{\downarrow\downarrow})^{T}$~\cite{PhysRevB.97.060510}.

In the zero-SOC limit, after expressing the generalized susceptibility in physical spin and translating the orbital index order, its spin and charge projections recover the susceptibilities of the standard RPA subsection. With the same pairing normalization, the even-parity OSP kernel recovers the spin-singlet kernel, while the odd-parity OSP and ESP kernels recover the spin-triplet sectors after transformation to the physical-spin basis.

In the RPA+SOC calculations, we use the same momentum mesh, temperature, and energy cutoff $\xi_c$ as in the calculations without SOC. For the RPA+SOC calculations, we find 1700 and 1860 $\mathbf{k}$ points on the Fermi surfaces for unstrained ($\eta = 0\%$) and biaxially strained ($\eta = 3\%$) systems, respectively.

\section*{Data availability}
The data supporting the conclusions of this study are provided in the Supplementary Information or Source Data file. Any additional data relevant to the study's findings are available from the corresponding author upon request.

\section*{Code availability}
The electronic structure calculations were performed using the proprietary code VASP~\cite{PhysRevB.54.11169} and the open-source code Wannier90~\cite{MOSTOFI2008685}. Wannier90 is freely distributed on academic use under the Massachusetts Institute of Technology (MIT) License.

\begin{acknowledgments}
H.C. is supported by the National Natural Science Foundation of China under project number 12374064 and 12434002, and Shanghai Municipal Eastern Talent Grant. B.M.A. acknowledges support from a research grant (VIL69220) from VIL-LUM FONDEN. A.K. acknowledges support by the Danish National Committee for Research Infrastructure (NUFI) through the ESS-Lighthouse Q-MAT and the use of resources in project UPPMAX 2026/1-3 provided by the National Academic Infrastructure for Supercomputing in Sweden (NAISS) at UPPMAX, funded by the Swedish Research Council through grant agreement no. 2022-06725. F.Y. is supported by the National Natural Science Foundation of China (NSFC) under the Grant No. 12574141 and 12234016, and the CAS Superconducting Research Project under Grant No. [SCZX-0101]. C.W. is supported by the National Natural Science Foundation of China under the Grant Nos. 12234016 and 12550402, 12574274 and the New Corner stone Science Foundation. C.X. is supported by the National Natural Science Foundation of China under project number 12404082. NYU High-Performance-Computing (HPC) provides computational resources.
\end{acknowledgments}

\newpage

\bibliographystyle{apsrev4-2}
\bibliography{main}






\end{document}